\documentclass[12pt]{article}
\usepackage{graphicx}
\usepackage{cite}
\usepackage{amsmath}
\usepackage{amssymb}
\usepackage{enumerate} 
\usepackage{latexsym}
\usepackage{color}
\usepackage{cite}
\usepackage{hyperref}
\usepackage{authblk}
\title{ Supersymmetric Structure of the Stochastic Stuart-Landau Oscillator}
\author{Ojaswini Sharma\thanks{Email: \texttt{ojaswini.sharma\_phd24@gla.ac.in}} \, and \, Aradhya Shukla\thanks{Email: \texttt{ashukla038@gmail.com}}}

\affil{Department of Physics, Institute of Applied Sciences and Humanities, \\GLA 
University, Mathura- 281406, Uttar Pradesh , India}
\date{}

\begin{document}
\maketitle

\vskip 2.5 cm


\vskip -2cm
\noindent
{\bf Abstract:} We investigate the stochastic Stuart-Landau oscillator using supersymmetric quantum mechanics within the Fokker-Planck framework. The drift separates into radial relaxation towards the limit cycle and divergence-free rotational motion. A similarity transformation maps the Fokker-Planck equation to an effective Hamiltonian with commuting radial and rotational parts. In the rotationally invariant sector, the radial Hamiltonian admits an exact supersymmetric factorization. Its normalizable zero mode reproduces the stationary probability density, while the partner radial Hamiltonians possess identical positive energy spectra, subject to compatible operator domains. The radial eigenvalues remain unaffected of rotational part of potential. Accordingly, the real parts determine the decay of the probability modes, while the imaginary parts describe their angular oscillations.

\vskip 1cm


\newpage

\section{Introduction}
The self-sustained oscillations occur in a wide range of nonlinear physical systems. They emerge from the competition between an instability that amplifies perturbations and nonlinear effects that limit their growth \cite{Nayfeh1979}. A canonical description of this behavior is provided by the Stuart-Landau equation \cite{Landau,Stuart1958}. Originally introduced as a normal form for oscillatory instability, it was later established as the universal amplitude equation near a supercritical Hopf bifurcation \cite{Guckenheimer1983,Kuramoto1984,Crawford1991}. The Stuart-Landau (SL) oscillator captures the essential amplitude-phase dynamics associated with the formation of a stable limit cycle \cite{lor}. In spatially extended systems, the complex Ginzburg-Landau equation extends this description to include nonlinear oscillations and pattern formation \cite{AransonKramer2002}. SL-type models have also been used to study fluid and hydrodynamic instabilities, coupled-oscillator networks \cite{dutta, wil}, and optical and photonic systems \cite{LeGal2001,Harrison2020,Kumar2021,Mahmoud2024}.

Noise in nonlinear oscillators influences both amplitude and phase evolution, thereby affecting the coherence of their oscillations \cite{Bressloff2018,Remlein2022}. The dynamics of the stochastic SL oscillator is well described by the Langevin equation or equivalently formulated in terms of the corresponding Fokker-Planck (FP) equation.\cite{Cai1988, Gardiner2004}. The FP equation governs the time evolution of the probability density of stochastic trajectories, providing information about both the stationary state and the relaxation dynamics of the system \cite{Pavliotis2014}. A similarity transformation can be used to recast the FP operator into a Schr\"odinger type operator \cite{Ris1991}. For an appropriate drift field, the ground state of the effective Hamiltonian is directly related to the stationary probability density of the corresponding FP equation \cite{thomas,Pavliotis2014}. This correspondence provides a natural motivation for applying supersymmetric quantum mechanics (SUSY QM) to the FP framework.\cite{Feig1983,Bern1984,Mar1988,Iof2020,Choon2025}. In this approach, the effective Hamiltonian is factorized into first order creation and annihilation operators, which exposes its supersymmetric structure and the associated spectral relations \cite{Jun1996,mie,CooperKhareSukhatme1995}. SUSY methods have also been used to construct exact and higher order transformations of FP equations \cite{Ramos2009,aop} and to investigate stochastic processes, including thermally activated dynamics and protein-folding kinetics \cite{March1989,Polotto2018}.

Beyond stochastic dynamics, SUSY QM has found applications in nonlinear wave equations \cite{and2012,NU2020} and optical systems \cite{Miri2013,miri1,mac}. In nonlinear wave theory, SUSY constructions have been connected with reflectionless potentials and soliton solutions of the nonlinear Schrödinger and sine-Gordon equations \cite{cooper2,asim,khare1997,ara2,nov,cnk2012,KollerOlshanii2011}. The correspondence between one-dimensional wave equations and SUSY partner Hamiltonians has also provided a basis for designing optical structures with related scattering and modal properties \cite{dutt,ara1,ara3,Miri2013}. Such structures have been realized experimentally in optical mode converters, where they enable control over modal content and light propagation \cite{Heinrich2014}. SUSY methods have further been extended to time-dependent optical systems \cite{Cont2019}. In this setting, temporal supersymmetry relates scattering properties and offers possibilities for designing reconfigurable optical structures \cite{GarciaMeca2020}. Higher order SUSY constructions have also been used to engineer photonic band gaps and introduce resonant states in optical structures \cite{Chandra2021}.

We consider a stochastic SL oscillator and derive the corresponding FP equation explicitly. Further, using the similarity transformation, we convert it into a   Schr\"odinger-type equation with effective Hamiltonian. The rotational symmetry of this Hamiltonian allows the angular dependence to be separated, reducing the problem to a set of one-dimensional radial Hamiltonians. We construct an explicit SUSY factorization in the rotationally invariant sector and examine the conditions under which the corresponding partner Hamiltonian has the same positive energy spectrum. We also determine how rotation enters the full eigenvalue spectrum and discuss the role of operator domains and boundary conditions in the factorization.

The paper is organized as follows. Section 2 introduces the stochastic SL oscillator and derives its  FP equation. A similarity transformation is then used to obtain the effective Hamiltonian. Section 3 develops the radial formulation, followed by the supersymmetric construction and analysis of the partner potentials and spectral pairing. The contribution of rotation to the full spectrum is also examined. We conclude in Section 4.

\section{Stochastic Stuart-Landau Oscillator and Effective Hamiltonian}
\label{sec:SL_effective_Hamiltonian}

The SL oscillator describes a self-sustained nonlinear
system whose deterministic dynamics approaches a stable limit cycle.
We consider the complex amplitude $z=x+iy$, governed by \cite{Landau, Stuart1958}
\begin{equation}
    \dot z(t)=\left[a^2-|z(t)|^2\right]z(t)+i\omega z(t),
\label{eq:SL}
\end{equation}
with parameter $a>0$ estimating es the limit cycle radius and $\omega$
denotes the intrinsic angular frequency. In polar coordinates,
$z=re^{i\theta}$, the deterministic equations become
\begin{equation}
    \dot r=(a^2-r^2)r,
    \qquad
    \dot\theta=\omega.
\label{eq:SL_polar}
\end{equation}
The radial dynamics makes the origin unstable and drives trajectories
toward $r=a$, while the angular motion proceeds at a constant rate.
The resulting attractor is therefore a circular limit cycle.

To account for fluctuations around this deterministic motion, we
introduce additive complex Gaussian white noise:
\begin{equation}
    \dot z=\left[a^2-|z|^2\right]z+i\omega z+\eta(t),
    \qquad
    \eta(t)=\eta_x(t)+i\eta_y(t),
\label{eq:stochastic_SL}
\end{equation}
with zero mean and correlations
\begin{equation}
    \langle\eta_i(t)\rangle=0,
    \qquad
    \langle\eta_i(t)\eta_j(t')\rangle
    =2D\,\delta_{ij}\delta(t-t'),
    \qquad i,j=x,y.
\label{eq:noise}
\end{equation}
Here, $D>0$ is the diffusion coefficient, which sets the strength
of the stochastic fluctuations. The corresponding Cartesian drift
field can be written as
\begin{equation}
    \mathbf F(x,y)
    =(a^2-r^2)
    \begin{pmatrix}x\\y\end{pmatrix}
    +\omega
    \begin{pmatrix}-y\\x\end{pmatrix},
    \qquad r^2=x^2+y^2.
\label{eq:drift}
\end{equation}
where the first term produces radial relaxation, and  second term
generates rotation in the $(x,y)$ plane.

The probability density $P(x,y,t)$ associated with this stochastic
process obeys the FP equation \cite{Pavliotis2014}
\begin{equation}
    \frac{\partial P}{\partial t}
    =-\nabla\cdot(\mathbf F P)+D\nabla^2P
    \equiv L_{\rm FP}P.
\label{eq:FP}
\end{equation}
A useful feature of the SL drift is that its radial and rotational
parts can be separated. In particular, the radial drift derives
from the scalar potential
\begin{equation}
    U(r)=\frac{r^4}{4}-\frac{a^2r^2}{2},
\label{eq:U}
\end{equation}
while the rotational part is described by
\begin{equation}
    \mathbf J=\omega
    \begin{pmatrix}-y\\x\end{pmatrix}.
\label{eq:J}
\end{equation}
Thus, $\mathbf F=-\nabla U+\mathbf J$. The potential $U(r)$ has
a minimum at $r=a$ and a stationary point at the origin. Its
radial profile therefore reflects the deterministic attraction
toward the limit cycle. In contrast, $\mathbf J$ is divergence-free
and tangent to the level curves of $U$:
\begin{equation}
    \nabla\cdot\mathbf J=0,
    \qquad
    \mathbf J\cdot\nabla U=0.
\label{eq:J_properties}
\end{equation}
Consequently, rotation does not alter the radial drift potential.
It does, however, sustain a circulating probability current when
$\omega\neq0$. Using these properties, the FP operator takes the form
\begin{equation}
    L_{\rm FP}
    =D\nabla^2+\nabla U\cdot\nabla+\nabla^2U
    -\mathbf J\cdot\nabla.
\label{eq:LFP_decomposed}
\end{equation}
We now introduce the similarity transformation \cite{Ris1991}
\begin{equation}
    P(x,y,t)=e^{-U/(2D)}\Psi(x,y,t),
\label{eq:similarity}
\end{equation}
which converts the FP evolution into a
Schr\"odinger type equation \cite{thomas, Feig1982, aop},
\begin{equation}
    \frac{\partial\Psi}{\partial t}
    =-H_{\rm eff}\Psi,
    \qquad
    H_{\rm eff}
    =-e^{U/(2D)}L_{\rm FP}e^{-U/(2D)}.
\label{eq:Heff}
\end{equation}
The resulting operator separates into radial and rotational
contributions:
\begin{equation}
    H_{\rm eff}=H_0+H_{\rm rot},
    \qquad
    H_0=-D\nabla^2+V_{\rm eff}(r),
    \qquad
    H_{\rm rot}=\mathbf J\cdot\nabla
    =\omega\frac{\partial}{\partial\theta}.
\label{eq:H0_Hrot}
\end{equation}
with scalar effective potential generated by the transformation is
\begin{equation}
    V_{\rm eff}(r)
    =\frac{(\nabla U)^2}{4D}
    -\frac{1}{2}\nabla^2U
    =\frac{r^2(r^2-a^2)^2}{4D}-(2r^2-a^2).
\label{eq:Veff_SL}
\end{equation}
The effective potential contains contributions from the squared radial drift and its Laplacian. Their relative weights are determined by the diffusion coefficient. Rotational symmetry ensures that the radial Hamiltonian commutes with \(H_{\rm rot}=\omega\partial_\theta\), which is anti-Hermitian for periodic angular functions. Consequently, the full Hamiltonian is non-Hermitian for \(\omega\neq0\), whereas the radial Hamiltonian remains Hermitian on the chosen domain. 

\section{Radial Reduction of the Effective Hamiltonian}
The effective potential in Eq. (14) is invariant under rotation which allows radial and angular parts to be separated with eachother.
The 
eigenfunctions of the effective Hamiltonian can therefore be written as
\begin{equation}
\Psi(r,\theta)=R_m(r)e^{im\theta},
\qquad m\in\mathbb{Z},
\end{equation}
with $m$ being the angular momentum number.  Upon substituting the above equation in the
effective Hamiltonian given in Eq. (13), one gets the follwoing radial equation
\begin{equation}
\left[
-D\left(
\frac{d^2}{dr^2}
+\frac{1}{r}\frac{d}{dr}
-\frac{m^2}{r^2}
\right)
+V_{\rm eff}(r)
\right]R_m(r)
=\epsilon_{n,m}R_m(r),
\end{equation}
where $\epsilon_{n,m}$ denotes the radial eigenvalue, with $n$ labeling 
the radial states. The angular dependence is encoded in the centrifugal 
contribution $Dm^2/r^2$, which modifies the radial dynamics in different 
angular momentum sectors. The rotational part of the effective 
Hamiltonian acts independently on the angular factor and contributes 
the eigenvalue $im\omega$.

To express the radial problem in the standard one-dimensional 
Schr\"odinger form, we consider the reduced radial function as
\begin{equation}
R_m(r)=\frac{u_{n,m}(r)}{\sqrt{r}}.
\end{equation}
This transformation absorbs the radial measure $r\,dr$ into the 
wavefunction and eliminates the first derivative term. The resulting 
eigenvalue equation becomes
\begin{equation}
H_m u_{n,m}(r)=\epsilon_{n,m}u_{n,m}(r),
\qquad
H_m=-D\frac{d^2}{dr^2}+V_m(r),
\end{equation}
with the effective radial potential
\begin{equation}
V_m(r)=V_{\rm eff}(r)
+\frac{D}{r^2}\left(m^2-\frac14\right).
\end{equation}
The additional inverse square contribution contains two distinct terms. 
The $Dm^2/r^2$ term represents the centrifugal barrier associated with 
angular momentum, whereas the $-D/(4r^2)$ term arises from the radial 
transformation. Thus,  the rotationally invariant sector retains 
an inverse-square contribution in its reduced radial Hamiltonian.

For the SL oscillator, the radial potential takes the 
explicit form
\begin{equation}
V_m(r)=
\frac{r^2(r^2-a^2)^2}{4D}
-(2r^2-a^2)
+\frac{D}{r^2}\left(m^2-\frac14\right).
\end{equation}
The first term determines the large $r$ confinement, while the second 
term modifies the potential at finite radius. The inverse-square term 
governs the behaviour near the origin and distinguishes the different 
angular momentum sectors. The supersymmetric construction developed 
below is restricted to the rotationally invariant sector, $m=0$, for 
which the radial potential reduces to
\begin{equation}
V_0(r)=
\frac{r^2(r^2-a^2)^2}{4D}
-(2r^2-a^2)
-\frac{D}{4r^2}.
\end{equation}
This potential provides the starting point for the subsequent 
supersymmetric factorization. The inverse square contribution must be 
retained because it originates from the radial reduction and affects 
the boundary behaviour of the wavefunction at the origin.

\subsection{Supersymmetric Factorization and Superpotential}
\label{sec:SUSY_factorization}

The radial Hamiltonian obtained admits a supersymmetric 
factorization in the one-dimensional formulation. We first establish 
the general construction for an arbitrary angular sector and then 
identify an exact solution in the rotationally invariant sector, 
$m=0$.

To this end, we introduce the first order operators \cite{Jun1996, CooperKhareSukhatme1995}
\begin{equation}
A_m
=
\sqrt{D}\frac{d}{dr}+W_m(r),
\qquad
A_m^\dagger
=
-\sqrt{D}\frac{d}{dr}+W_m(r),
\label{eq:SUSY_Aoperators}
\end{equation}
where $W_m(r)$ is the superpotential associated with the radial 
Hamiltonian. The adjoint is understood with respect to the reduced 
radial measure $dr$, subject to the appropriate boundary conditions. 
Their product gives
\begin{equation}
A_m^\dagger A_m
=
-D\frac{d^2}{dr^2}
+W_m^2(r)-\sqrt{D}\,W_m'(r).
\label{eq:SUSY_factor_product}
\end{equation}
The radial Hamiltonian can consequently be factorized as \cite{cooper2, asim}
\begin{equation}
\mathcal H_m^{(-)}
=
A_m^\dagger A_m+E_{0,m},
\label{eq:SUSY_factorization}
\end{equation}
where $E_{0,m}$ denotes the ground state energy in the $m^{\text{th}}$ angular 
sector. We identify the original radial Hamiltonian with $\mathcal H_m^{(-)}\equiv H_m$.  Comparing the potential terms yields the Riccati equation
\begin{equation}
W_m^2(r)-\sqrt{D}\,W_m'(r)
=
V_m(r)-E_{0,m}.
\label{eq:Riccati}
\end{equation}
This equation provides the connection between the radial potential 
and its supersymmetric representation. It also allows the 
superpotential to be determined directly from the ground state 
properties of the Hamiltonian.

For a normalizable, nodeless ground state $u_{0,m}(r)$, the 
factorization condition $A_m u_{0,m}(r)=0$ gives\cite{CooperKhareSukhatme1995, khare1997}
\begin{equation}
W_m(r)
=
-\sqrt{D}\,
\frac{u_{0,m}'(r)}{u_{0,m}(r)}.
\label{eq:superpotential_groundstate}
\end{equation}
Thus, knowing the groud state one can obtain the corresponding superpoettial and vice-versa\cite{}. This interrelate the supersymmetric structure and the energy spectra of radial Hamiltonian.

In the rotationally invariant sector, $m=0$, the inverse square 
contribution arising from the radial reduction is retained in the 
Riccati equation. In this regime, the superpotential is given as 
\begin{equation}
W_0(r)
=
\frac{1}{2\sqrt{D}}
\left[
r(r^2-a^2)-\frac{D}{r}
\right].
\label{eq:W0_exact}
\end{equation}
Putting the above equation and the obtained radial potential into Eq.~\eqref{eq:Riccati}, one directly gets $E_{0,0}=0$. 
Further, using the annihilation condition  $A_0\,u_{0,0}(r)=0$ one obtains zero mode as following
\begin{equation}
u_{0,0}(r) \propto \sqrt{r}\,
\exp\left[-\frac{1}{2D}\left(
\frac{r^4}{4}-\frac{a^2r^2}{2}\right)
\right].
\label{eq:u00}
\end{equation}
It is important to mention that the normalizability at the large radius for $D>0$ is maintained by the  quartic term and the behaviour 
near the origin is controlled by the  $\sqrt{r}$ term. Applying the Eq. (17), one directly gets the radial part of the wavefunction as
\begin{equation}
R_0(r)
\propto
\exp\left[-\frac{U(r)}{2D}\right],
\qquad
U(r)=\frac{r^4}{4}-\frac{a^2r^2}{2}.
\label{eq:R00}
\end{equation}
From the above result, one can draw direct link between the  ground state and the stationary of 
radial FP equation. Interestingly the radial probability density is obtained by
$|u_{0,0}(r)|^2$, while $|R_0(r)|^2$ represents the corresponding 
density w.r.t. the two dimensional measured area. The 
supersymmetric zero mode therefore reproduces the stationary 
distribution obtained from the stochastic dynamics. The behavior of stationary state for different values of difuusion strength is shown in Figure 1. One easily see the effect of diffusion as it broadens the distribution and maxima shifts towards the larger $r$.

\begin{figure}[htbp]
    \centering
    \includegraphics[width=0.80\textwidth]{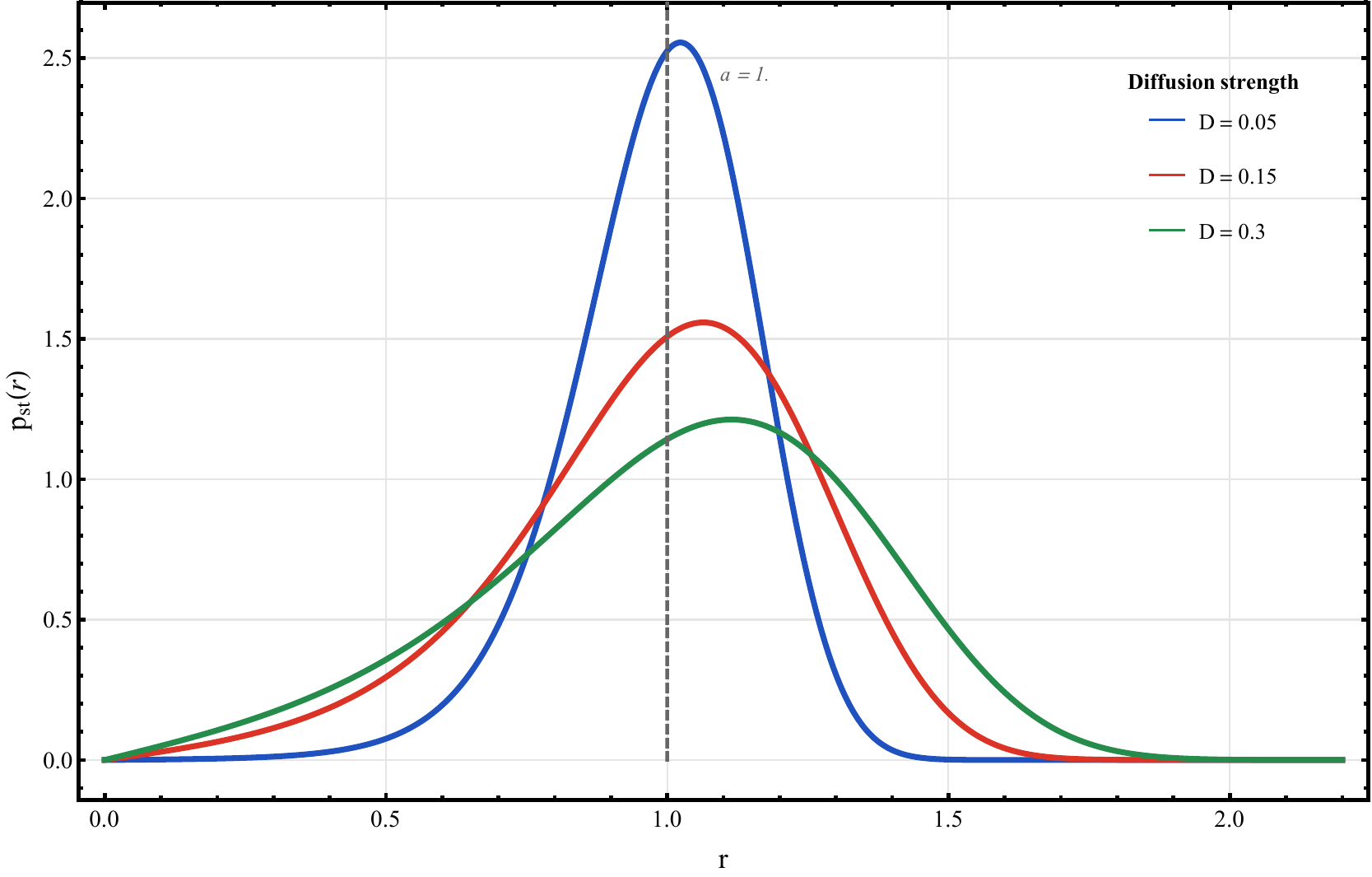}
    \caption{Stationary radial probability distribution
    $p_{\mathrm{st}}(r)$ of the stochastic SL
    oscillator for $a=1$ and at different diffusion strengths.}
    \label{fig:stationary_distribution}
\end{figure}

For nonzero angular momentum, the centrifugal contribution changes 
the Riccati equation and consequently modifies the superpotential. 
Equation~\eqref{eq:superpotential_groundstate} remains valid, 
provided the corresponding radial ground state is known. The 
elementary solution in Eq.~\eqref{eq:W0_exact} is therefore specific 
to the $m=0$ sector and cannot be extended to arbitrary $m$ without 
solving the associated Riccati equation.

The supersymmetric partner Hamiltonian is obtained by reversing 
the order of the first order operators:
\begin{equation}
\mathcal H_m^{(+)}
=
A_m A_m^\dagger+E_{0,m}.
\label{eq:partner_H_general}
\end{equation}
The two partner Hamiltonians are governed by the potentials
\begin{equation}
V_m^{(\pm)}(r)
=
W_m^2(r)
\pm\sqrt{D}\,W_m'(r)+E_{0,m},
\label{eq:partner_potentials}
\end{equation}
where $V_m^{(-)}(r)$ corresponds to the original radial 
Hamiltonian. Their difference is entirely determined by the 
derivative of the superpotential. This relation provides the 
basis for investigating the spectral correspondence between the 
original and partner Hamiltonians. The explicit partner structure 
and its consequences for the energy spectrum are considered in 
the following subsection.

\subsection{Partner Potentials and Radial Eigenstates}
\label{sec:partner_potentials_wavefunctions}

The supersymmetric partner potentials follow from the two possible
orderings of the first order operators introduced in
Sec.~\ref{sec:SUSY_factorization}. In the rotationally invariant sector, the exact superpotential
in Eq.~\eqref{eq:W0_exact} gives the partner potential
\begin{equation}
V_0^{(+)}(r)
=
\frac{r^2(r^2-a^2)^2}{4D}
+r^2+\frac{3D}{4r^2}.
\label{eq:V0plus}
\end{equation}

The main difference between the two sectors appears near the
origin, where their potentials behave as
\begin{equation}
V_0^{(-)}(r)\sim-\frac{D}{4r^2},
\qquad
V_0^{(+)}(r)\sim\frac{3D}{4r^2},
\qquad r\rightarrow0.
\label{eq:partner_short_distance}
\end{equation}
The original potential thus contains an attractive inverse square
term at the critical coupling, while its partner has a repulsive
singularity. This difference affects the admissible radial
behaviour at the origin and makes the choice of operator domain
essential for the spectral correspondence.

At large radius, both potentials have the same leading behaviour,
\begin{equation}
V_0^{(\pm)}(r)\sim\frac{r^6}{4D},
\qquad r\rightarrow\infty.
\label{eq:partner_asymptotic}
\end{equation}
For $D>0$, this common sextic growth confines the radial states.
The two partner Hamiltonians therefore differ in their
short-distance structure, while sharing the same leading
confining behaviour. For $m=0$, the attractive inverse-square term in
$V_0^{(-)}$ is at the critical coupling. The two local
solutions near the origin behave as $\sqrt{r}$ and
$\sqrt{r}\ln r$, and both are square-integrable with
respect to $dr$. We choose the Friedrichs extension of
$\mathcal H_0^{(-)}$, which excludes the logarithmic
solution and imposes
\begin{equation}
u(r)=C\sqrt{r}+o(\sqrt{r}),
\qquad r\rightarrow0.
\label{eq:boundary_condition}
\end{equation}
Under $A_0$, this boundary behaviour maps to the
admissible $r^{3/2}$ behaviour of the partner
Hamiltonian. The two operators therefore have
compatible domains for the supersymmetric spectral
pairing.

\begin{figure}[htbp]
    \centering
    \includegraphics[width=0.80\textwidth]{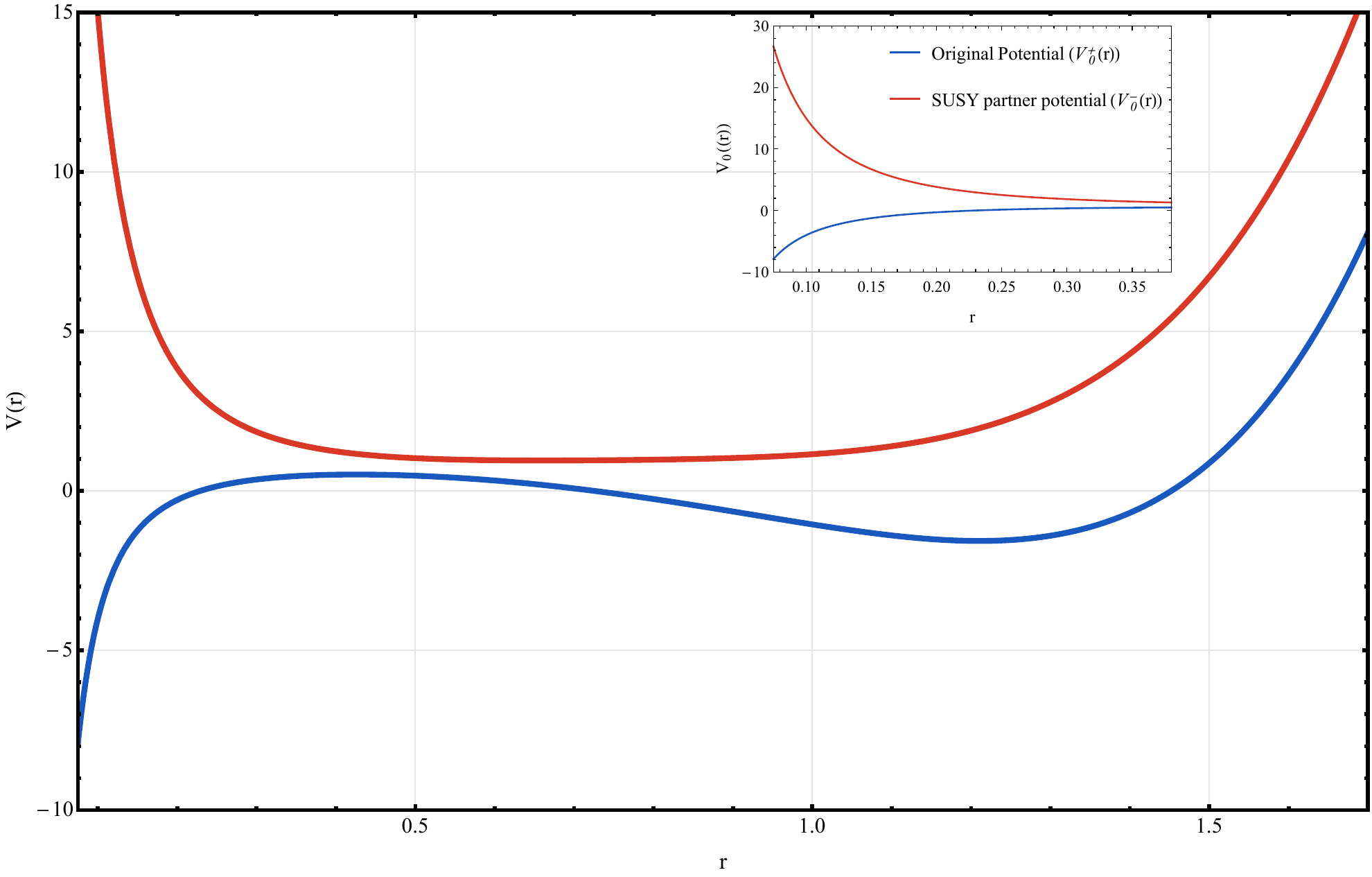}
     \caption{Original radial potential \(V_0^{(-)}(r)\) and its supersymmetric partner \(V_0^{(+)}(r)\) for \(a=1\) and \(D=0.2\). their contrasting inverse square behaviour near the origin is highlighted in inset.}
    \label{fig:SUSY_Plot}
\end{figure}

Their spectral relation is expressed through the intertwining
identities
\begin{equation}
A_0\mathcal H_0^{(-)}
=\mathcal H_0^{(+)}A_0,
\qquad
A_0^\dagger\mathcal H_0^{(+)}
=\mathcal H_0^{(-)}A_0^\dagger.
\label{eq:intertwining_partner}
\end{equation}
The ground state of $\mathcal H_0^{(-)}$ is annihilated by
$A_0$ and consequently has no partner state. Its exact
wavefunction has already been obtained in
Sec.~\ref{sec:SUSY_factorization}. In the original
two-dimensional representation, its probability density
reproduces the stationary distribution of the FP
equation. The absence of this zero-energy state from the
partner spectrum is the characteristic feature of unbroken
supersymmetry.

The positive energy states are related by the supersymmetric
intertwining operators. For a normalized excited state
$u_n^{(-)}(r)$ with eigenvalue $E_n^{(-)}>0$, the corresponding
partner state is
\begin{equation}
    u_n^{(+)}(r)
    =
    \frac{1}{\sqrt{E_n^{(-)}}}\,
    A_0u_n^{(-)}(r).
\label{eq:excited_partner}
\end{equation}
It has the same eigenvalue and unit norm on the
domains specified above. The zero-energy ground state
remains unpaired.

The sextic radial potential is not shape invariant.
Thus, the exact factorization determines the ground state
and relates the positive energy spectra, but does not yield
closed form excited states. Their eigenvalues and
eigenfunctions must be obtained from the radial eigenvalue
equation. The present exact construction is restricted to
$m=0$; extending it to nonzero angular momentum requires
an independent solution of the corresponding Riccati equation.

\subsection{Spectral Structure and the Role of Rotation}
\label{sec:SUSY_spectrum_rotation}

The preceding analysis established the SUSY factorization of the radial Hamiltonian in the \(m=0\) sector, together with the pairing of its positive-energy states. Rotation does not affect this radial construction. Its contribution is described by \(H_{\rm rot}=\omega\partial_\theta\), which commutes with the radial Hamiltonian:
\begin{equation}
[\mathcal H_m,H_{\rm rot}]=0,
\label{eq:SUSY_rotation_commutation}
\end{equation}
so that the radial and angular contributions can be treated independently.

The radial potential depends on the angular momentum quantum number only through \(m^2\). Consequently, the \(m\) and \(-m\) sectors have identical radial eigenvalues. Including the rotational contribution, the eigenvalues of the full effective Hamiltonian are
\begin{equation}
E_{n,\pm m}
=\varepsilon_{n,m}\pm im\omega,
\label{eq:complex_conjugate_spectrum}
\end{equation}
where \(\varepsilon_{n,m}\) denotes the radial eigenvalue. For real \(\omega\), these eigenvalues form a complex-conjugate pair. Their real parts are determined by the radial dynamics, whereas their imaginary parts arise from angular motion.
Under the effective evolution, the real parts govern the exponential decay of the modes, while the imaginary parts give rise to their temporal oscillations. The spectra of the excited states has to be determined numerically as the radial potential is not shape invariant. The exact ground state and the SUSY spectral relations established in the \(m=0\) sector provide useful analytical checks on this calculation.

\section*{Conclusion}
In this work, we formulate the stochastic SL oscillator within the framework of supersymmetric quantum mechanics, starting from its FP description. The radial and rotational components of deterministic drift drives the system to a limit cycle and generates the circulating probability current, respectively. We exploit the similarity transformation to convert the FP operator in effective Hamiltonian form. Interestingly, one can reproduce of stationary probability distribution of the oscillator  using the inverse similarity transformation of normalized ground state.  We observed parts commutes with each other enabling one to analyse them independently.

The radial Hamiltonian is factorised exactly in rotationally invariant regime  (\(m=0\)).  The energy spectra of partner potential is identical to the original potential except for the ground state. The spectral pairing remains valid under the chosen operator domains and boundary conditions at the origin. The two partner potentials have the same leading sextic behaviour at large radius, but differ in their inverse square terms near the origin. These features establish unbroken
supersymmetry in the $m=0$ sector. Rotation does not modify the radial factorization as it only provide an imaginary contribution to the eigenvalues,
which produces oscillatory evolution of the FP
modes. Their decay rates are determined by the radial
eigenvalues. The sectors with opposite angular momenta
therefore form complex conjugate pairs. The exact
supersymmetric construction obtained here is restricted
to $m=0$. Its extension to nonzero angular momentum
requires an independent determination of the corresponding
superpotential. Furthermore, the radial potential is not
shape invariant, so the excited state eigenvalues do not
follow from an algebraic construction and require numerical
solution of the radial eigenvalue problem.

The results establish a direct connection between the
stationary state, radial relaxation, and angular oscillations
of the stochastic SL oscillator. They also show
how supersymmetric factorization provides an analytical
description of its radial spectral structure.

\end{document}